\documentclass[twocolumn,superscriptaddress,nofootinbib,floatfix,aps,prb,citeautoscript,longbibliography]{revtex4-2}
\usepackage[utf8]{inputenc}
\usepackage[T1]{fontenc}
\usepackage{lineno}
\usepackage[colorlinks=true,linkcolor=blue,citecolor=blue,urlcolor=blue]{hyperref}
\usepackage{graphicx}
\usepackage{xcolor}
\usepackage{xstring}
\usepackage{array}
\usepackage{dcolumn}
\usepackage{booktabs}
\usepackage{bm}
\usepackage{multirow}
\usepackage[version=4]{mhchem}
\usepackage{cleveref}
\usepackage{orcidlink}
\usepackage{float}

\newcommand{\edityk}[1]{\textcolor{red}{ #1 }}

\newcommand{\jsnu}{Laboratory of Quantum Functional Materials Design and Application, School of Physics and Electronic Engineering, Jiangsu Normal University, Xuzhou 221116, China}

\newcommand{\nanda}{National Laboratory of Solid State Microstructures, School of Physics, and Collaborative Innovation Center of Advanced Microstructures, Nanjing University,
Nanjing 210093, China}

\begin{document}
\title{Helium Trapping in Mg–Silicates at Multi-Megabar Pressures}

\author{Kang Yang}\thanks{These authors contributed equally}
\affiliation{\jsnu}
\author{Tianheng Huang}\thanks{These authors contributed equally}
\affiliation{\nanda}
\author{Wenwen Cui}
\affiliation{\jsnu}
\author{Jian Hao}
\affiliation{\jsnu}
\author{Jingming Shi}\email{jingmingshi@jsnu.edu.cn}
\affiliation{\jsnu}
\author{Jian Sun}\email{jiansun@nju.edu.cn}
\affiliation{\nanda}
\author{Yinwei Li}\email{yinwei\_li@jsnu.edu.cn}
\affiliation{\jsnu}
\text{}
\date{\today}

\begin{abstract}

~\edityk{Mg-silicates are among the most abundant minerals in planetary interiors and may represent potential hosts for helium incorporation. However, how helium interacts with dense silicate frameworks and the mechanisms enabling its incorporation remain largely unknown. Here, combining machine learning-accelerated crystal structure searches with first-principles calculations, we investigate helium-silicate system to explore material physics underlying this problem and finally identify two remarkable stable helium silicates,} \ce{Mg2SiO4He} and \ce{Mg2SiO4He2}, at 250–930 GPa and 0 K. Quasi-harmonic free-energy calculations further show that the stability window can be substantially lowered toward pressures near 135 GPa under thermal conditions. These phases stabilize via pressure-induced reorganization of post-perovskite–derived Mg–Si–O frameworks, generating interstitial cavities that trap helium without direct chemical bonding. Quantitative analysis suggests that favorable volume reduction plays a dominant role in their stabilization as pressure increases. These results establish a new class of He-bearing dense silicates, provide a microscopic perspective on how inert helium may be accommodated in chemically realistic silicate frameworks under extreme conditions. \edityk{The overlap between the predicted stability fields and extreme pressure–temperature conditions relevant to planetary interiors suggests that Mg–silicate frameworks may represent previously unrecognized hosts for helium.}

\end{abstract}
\maketitle

\section{Introduction}

Helium is the second most abundant element in the universe after hydrogen and is widely present in the atmospheres of giant planets such as Jupiter, Uranus, and Neptune~\cite{guillot1999interiors,hubbard1981interiors,stevenson1982interiors,hubbard1980structure,gautier1981helium,conrath1987helium}. Investigating the physical and geochemical properties of helium under extreme temperature and pressure conditions is therefore essential for understanding the internal structure and evolution of these planets~\cite{olson2022primordial,bouhifd2013helium, mukhopadhyay2019noble,french2015broad,williams2019primitive,nettelmann2013new}. Considerable progress in geochemistry and mineral physics has highlighted helium’s influence on minerals such as H$_2$O, NH$_3$, CH$_4$, and MgSiO$_3$, suggesting that helium may be trapped within planetary interiors at depth ~\cite{liu2020plastic,liu2019multiple,shi2020formation,gao2020coexistence,zhang2018rare,french2015broad,williams2019primitive,jackson2021spatial,mukhopadhyay2019noble}.  Furthermore, the newly proposed planetary model for Uranus and Neptune allows both hydrogen, helium, ices and rocks to be present in mantle region~\cite{ramirez2026reassessing,morf2025icy}, increasing the likelihood of contact between helium and silicate/oxide materials at depth. However, the microscopic mechanism by which chemically inert helium can be incorporated and stabilized within these dense frameworks under extreme conditions remains poorly understood.

Although helium is the most inert element in the periodic table, numerous theoretical studies have predicted the possible existence of various helium compounds under high pressure~\cite{liu2025non,dong2017stable,PhysRevLett.134.084101,liu2018reactivity,gao2019prediction}, and several such compounds have since been synthesized through high-pressure experiments~\cite{dong2017stable,PhysRevLett.134.084101}. In particular, recent high-pressure studies have demonstrated that helium can be stabilized in relatively simple compounds via more than one microscopic route~\cite{liu2025non,bai2019electrostatic}. In ionic compounds with unequal cation–anion ratios (AB$_2$ or A$_2$B type), as well as in polar molecular systems~\cite{liu2018reactivity} such as NH$_3$ in the pressure range of 3–500 GPa, long-range electrostatic interactions can favor helium insertion under compression by reducing the Madelung penalty associated with repulsion among the majority ions. By contrast, in AB-type compounds such as NaCl, helium stabilization has been linked to the release of electrostatic stress generated by cation–anion size mismatch~\cite{liu2025non}. These results broaden the view of helium chemistry under compression~\cite{ball2019helium,hermann2019geoscience}: Helium is not only relevant to atmospheric volatiles, but may also interact with dense materials in planetary interiors. Yet Mg–silicate, widely exist in the planetary interior, has remained essentially unexplored.

The Mg–Si–O system is one of the most fundamental oxide frameworks in planetary interiors, drawing particular interest across high-pressure physics, mineral physics, and planetary science~\cite{niu2015prediction,liu1975post,oganov2004theoretical,tschauner2014discovery,umemoto2011two}. Therefore the interaction between He and Mg–silicates becomes a fundamental question in high-pressure helium chemistry. In particular, the nature of He stabilization—whether governed by bonding, electronic redistribution, or pressure-induced confinement—provides the key microscopic issue. Identifying such phases would provide a microscopic perspective on volatile accommodation under extreme conditions. Their physical properties, including elastic response and thermal conductivity, would further offer a useful link between high-pressure crystal physics and constrained implications for planetary interiors~\cite{PhysRevB.106.014108,f9zg-l513,zhang2018rare}.

\begin{figure*}[htp]
  \centering
    \includegraphics[width=0.8\linewidth,angle=0]{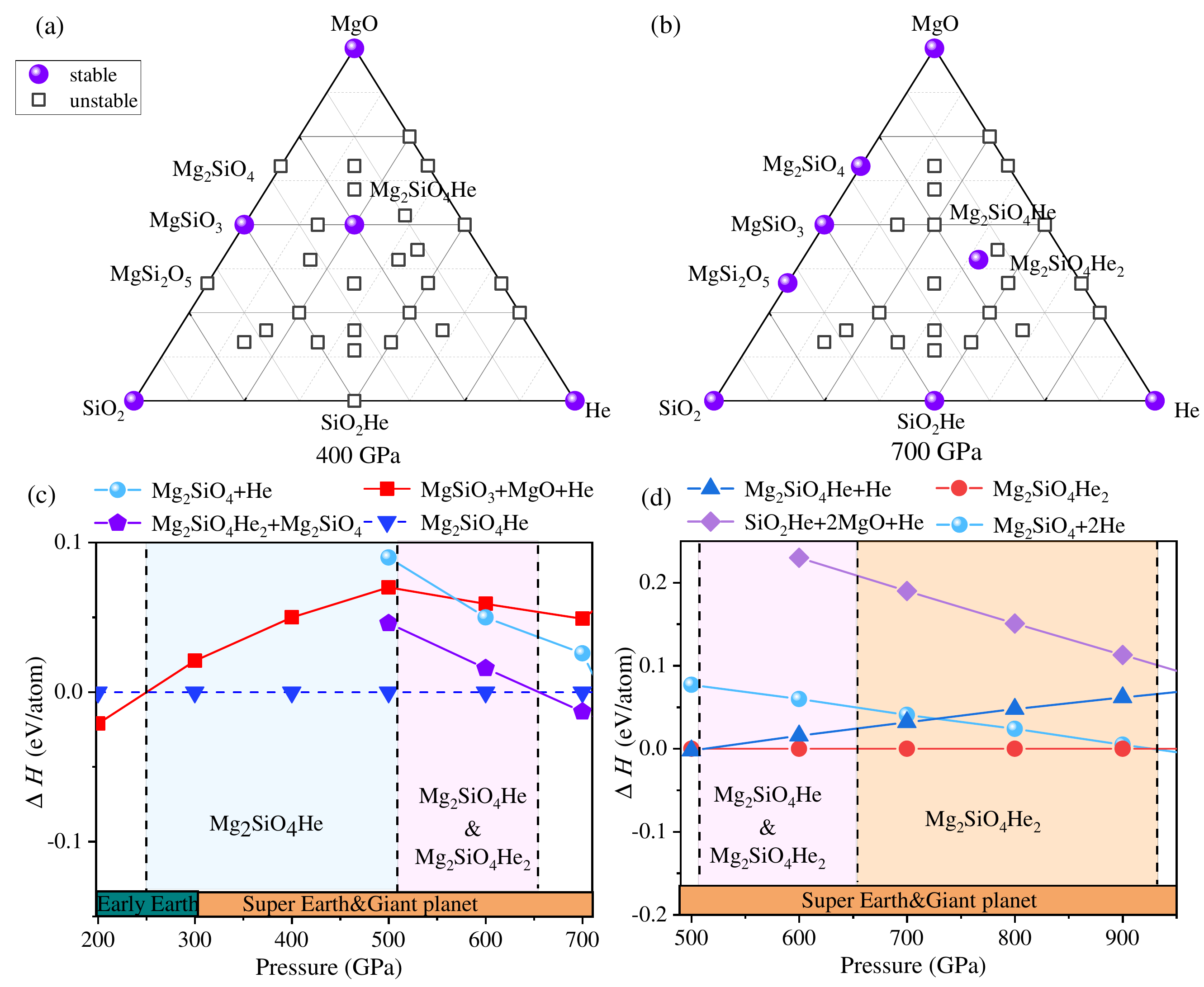} 
    \caption{\label{fig:1} (a-b) The ternary phase diagram of MgO-SiO$_2$-He system. Solid circle represent the thermodynamically stable structure, while open square shows the unstable.
    B1 and B2 phases of MgO at 300-1000 GPa, pyrite-SiO$_2$, $R\bar{3}$ - SiO$_2$, and F$_2$P-SiO$_2$ at 300 -1000 GPa are adopt in ref~\cite{PhysRevLett.126.035701,niu2015prediction}. (c-d) Pressure dependence of the formation enthalpy relative to main minerals discovered in the Earth within the relative pressure range.}
\end{figure*}

Motivated by these broader questions, we investigate the MgO–SiO$_2$–He system at multi-mega-bar pressures to identify helium-bearing phases and the corresponding microscopic trapping mechanisms within the Mg–silicate backbone. We predict two helium silicates—\ce{Mg2SiO4He} and \ce{Mg2SiO4He2}—which become thermodynamically stable above 250 GPa at 0 K. Their stabilization is associated with a pressure-induced reorganization of the Mg–Si–O framework, which creates interstitial cavities that accommodate helium without direct chemical bonding. Thermodynamic analysis further suggests that favorable volume reduction under compression plays a major role in stabilizing these phases. High pressure and high temperature (HPHT) phase diagram shows that the stability window can be substantially lowered to pressures near 135 GPa under extreme thermal conditions and exhibits the consistence with the geotherm of giant planets, indicating the possible relevance. The present work is therefore aimed first at understanding the high-pressure behavior of helium in a chemically realistic mineral framework, while provide basic information to deep research of other related field.

The phase diagrams of the MgO-SiO$_2$-He system at 400 GPa and 700 GPa illustrated in Fig.~\ref{fig:1}(a) and~\ref{fig:1}(b) respectively, and reveal two thermodynamically stable helium silicates. At 400 GPa, \ce{Mg2SiO4He} stabilizes in the $Pbam$ structure, lying below all competing binary and ternary decompositions, and remains its stability up to 653 GPa [Fig.~\ref{fig:1}(c)]. With increasing pressure, \ce{Mg2SiO4He2} emerges at~510 GPa and remains stable up to 930 GPa [Fig.~\ref{fig:1}(d)]. The robustness of these phases is confirmed using multiple exchange–correlation treatments (PBE+DFT-2 and PBE+DFT-3), yielding consistent stability ranges (Fig. S1 in SM).

 \begin{figure*}[htp]
  \centering
  \begin{tabular}{cc}
  \includegraphics[width=0.8\linewidth,angle=0]{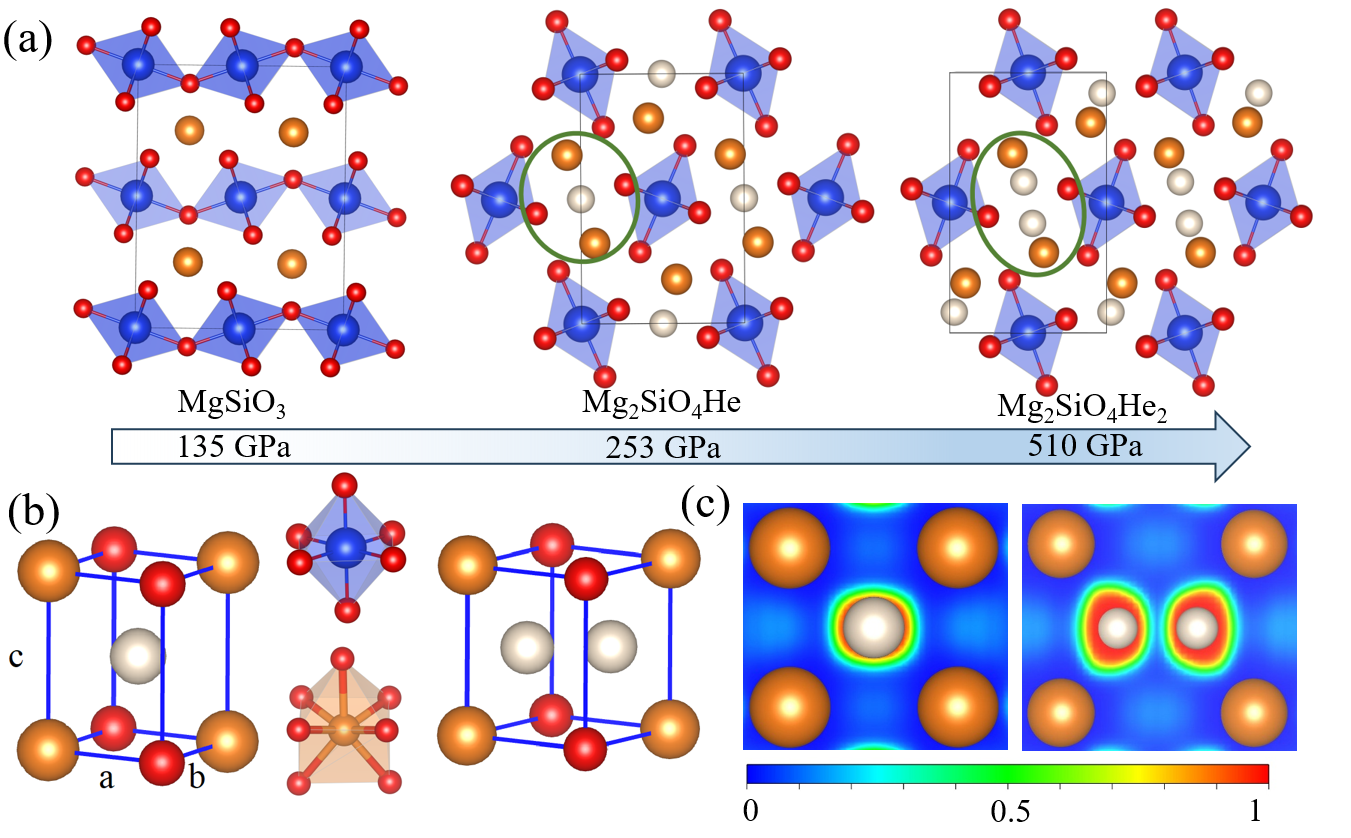}
  \end{tabular}
    \caption{\label{fig:2} (a) Ppv-phase of \ce{MgSiO3} and $Pbam$ phase of the helium-bearing compound Mg$_2$SiO$_4$He and Mg$_2$SiO$_4$He$_2$, respectively. Green circle points out the geometry capturing the helium. 
    Brown, blue, red, and white sphere represent the Mg, Si, O, and He atoms, respectively. Structural information is in Table S1 of SM. (b) The geometry of helium trapping, the SiO$_6$, and MgO$_7$ units. (c) The Electronic localized function (ELF) on the plane where the Mg atoms are located in above geometry.}
  \end{figure*}

Structural analysis shows that both \ce{Mg2SiO4He} and \ce{Mg2SiO4He2} evolve from a post-perovskite–derived MgSiO$_3$~\cite{niu2015prediction} framework [Fig.~\ref{fig:2}(a)]. In the parent PPv-MgSiO$_3$ structure, edge-sharing SiO$_6$ octahedra form continuous layers in the $xz$-plane, with Mg cations occupying eight-coordinate interlayer sites aligned linearly along the same direction. Under MgO enrichment and extreme compression, the SiO$_6$ network partially fragments, while excess Mg atoms reorganize into interlayer chains [middle part of Fig.~\ref{fig:2}(a)]. This cooperative rearrangement generates well-defined interstitial cavities that energetically accommodate helium atoms, leading to the stability of Mg$_2$SiO$_4$He. Increasing pressure enhances Mg migration toward SiO$_6$ units, enlarging these cavities and enabling successive helium uptake, leading to the stabilization of \ce{Mg2SiO4He2} [right part of Fig.~\ref{fig:2}(a)]. The geometries for trapping helium are cuboidal cavities with dimensions a~(\AA)~× b~(\AA)~× c~(\AA), as shown in Fig.~\ref{fig:2}(b), where 1.69 × 1.70 × 2.32 for Mg$_2$SiO$_4$He and 1.80 × 1.75 × 2.32 for Mg$_2$SiO$_4$He$_2$. It is clearly show that larger volume caused by Mg-O space enable the silicates contain helium atoms, leading to the stability of helium compounds. We also discover that Mg$_2$SiO$_4$He$_2$ exhibits significant elongation along the diagonal direction – a geometric reorganization reflected in the increased Mg-Mg separation (2.75~\AA~for Mg$_2$SiO$_4$He and 2.37~\AA~for Mg$_2$SiO$_4$He$_2$). This structural distortion correlates with the preferential alignment of the two He atoms along the elongated diagonal in Mg$_2$SiO$_4$He$_2$. It is worth to note that Helium remains electronically inert in these structures, occupying crystallographic voids rather than forming chemical bonds, as in SiO$_2$He\cite{ding2022formation,liu2022partially} This is supported by the electron localization function in Fig.~\ref{fig:2}(c), which shows no localized electron density between Mg–He or He–He pairs. \edityk{Existing helium-bearing compounds can be broadly classified into ionic/electride-type stabilization~\cite{liu2018reactivity,liu2025non}, and weak He–framework ionic interaction mechanisms~\cite{liu2022partially}. Here, Mg$_2$SiO$_4$He and Mg$_2$SiO$_4$He$_2$ represent a distinct mechanism in which helium is stabilized through pressure-induced reconstruction of a silicate framework and cavity confinement without significant electronic hybridization. This suggests a potential mechanism in which pressure-induced mineral phase transitions may provide an intrinsic pathway for noble-gas storage under extreme condition.}

\begin{figure*}[htp]
  \centering
  \begin{tabular}{cc}
  \includegraphics[width=0.8\linewidth,angle=0]{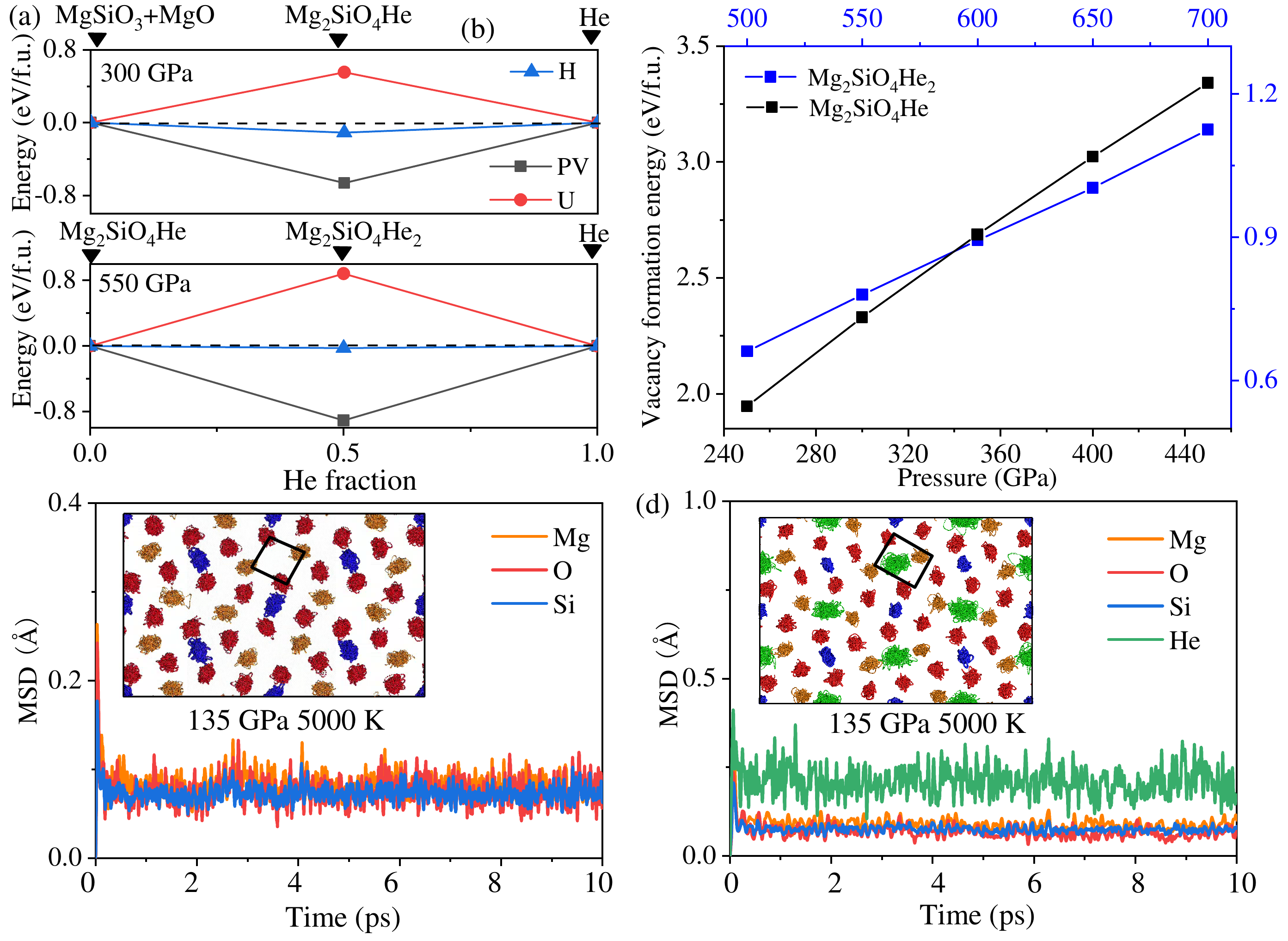}
  \end{tabular}
    \caption{\label{fig:3} (a) Pressure-dependent variation of enthalpy ($H$), pressure-volume ($PV$) term, and internal energy ($U$) for both predicted He-bearing phase. (b) Vacancy formation energy of supercell with 2 x 1 x 3 of He-bearing phase. (c-d) Calculated MSD results for Helium-free “host” framework Mg$_2$SiO$_4$ and Mg$_2$SiO$_4$He at 135 GPa and 5000 K, respectively. Inserted figure are atomic trajectories and empty black square show the geometry for trapping helium, which does not change when helium removal.}
\end{figure*}

In Fig.~\ref{fig:3}(a), we present relevant energetic terms affecting structure stability. It is seen that the enthalpy stabilization of both He-bearing phases share a common origin in the favorable volume reduction under compression since the $PV$ terms are favorable and dominant, while the microscopic mechanisms are not identical. For Mg$_2$SiO$_4$He, the key step is the pressure-induced reorganization of the Mg–Si–O framework, which generates a cavity-bearing host geometry capable of accommodating helium. In this step, the dominant negative $PV$ contribution is primarily associated with the framework reconstruction itself enabling the He-bearing phase have a dense backbone of Mg-Si-O. By contrast, for Mg$_2$SiO$_4$He$_2$ the host framework already exists in a helium-accommodating form and the additional structural adjustment accompanying the second He incorporation is much smaller. The further stabilization of Mg$_2$SiO$_4$He$_2$ can therefore be attributed more directly to the newly inserted He atom. The volume reduction is shown in Fig. S2, where volume decrease during the formation of He-bearing phase supports the analysis of energetic terms.

The robustness of the host framework is central to assessing volatile accommodation under extreme conditions. We therefore evaluated the corresponding vacancy-formation energy, which is positive and increases with pressure [Fig.~\ref{fig:3}(b)], indicating that partial He removal becomes progressively less favorable under compression. We further examined the fully He-free host framework, Mg$_2$SiO$_4$, under high-pressure and high-temperature conditions. The Mg–Si–O framework remains a well-defined local minimum with moderate local contraction around the vacant region and exhibits dynamical stability with non-zero phonon vibration frequency (Figs. S3 and S4). $Ab$ $initio$ molecular dynamics simulations (AIMD) show only bounded thermal vibrations around equilibrium positions, while structural relaxation after He removal does not lead to catastrophic collapse. [Figs.~\ref{fig:3}(c-d)]. These results indicate that the predicted He-bearing phases are not fragile clathrate-like structures that disintegrate upon He depletion; rather, the Mg–Si–O framework is intrinsically robust.

Phonon calculations confirm the dynamical stability of Mg$_2$SiO$_4$He and Mg$_2$SiO$_4$He$_2$, with no imaginary modes throughout the Brillouin zone at 600 GPa [Fig. S5 in SM]. Bader analysis shows negligible charge transfer to helium atoms [Fig. S6 in SM], while the Mg-Si-O framework comprises covalent SiO$_6$ octahedra and ionic Mg–O interactions [Fig.~\ref{fig:2}(b)]. The Si–O bonds exhibit strong covalent bond, as evidenced by the obvious localized electrons between Si and O atoms [Fig. S6 in SM], while O atoms carry charges of ~1.62 $e$, forming MgO$_7$ polyhedra [Fig.~\ref{fig:2}(c)] with an average bond length of 1.70~\AA. The resulting sevenfold coordination of Mg is highly unusual for Earth-forming silicates, different from the known eightfold and ninethfold coordination~\cite{niu2015prediction,li2022ultrahigh}. Strikingly, helium incorporation leads to an anomalous increase in the electronic band gap from 10.0 eV in Mg$_2$SiO$_4$He to 10.3 eV in Mg$_2$SiO$_4$He$_2$, as shown in the Fig. S7,  contrary to the conventional dopant-induced gap reduction. This behavior originates from pressure-driven reconfiguration of Mg–O orbitals, modulated by Coulomb shielding from interstitial helium. Correspondingly, the valence band edge is dominated by O-derived states, with mixed Mg–O character at deeper energies reflecting strong ionic bonding.
\begin{figure*}[htp]
  \centering
  \begin{tabular}{cc}
   \includegraphics[width=0.8\linewidth,angle=0]{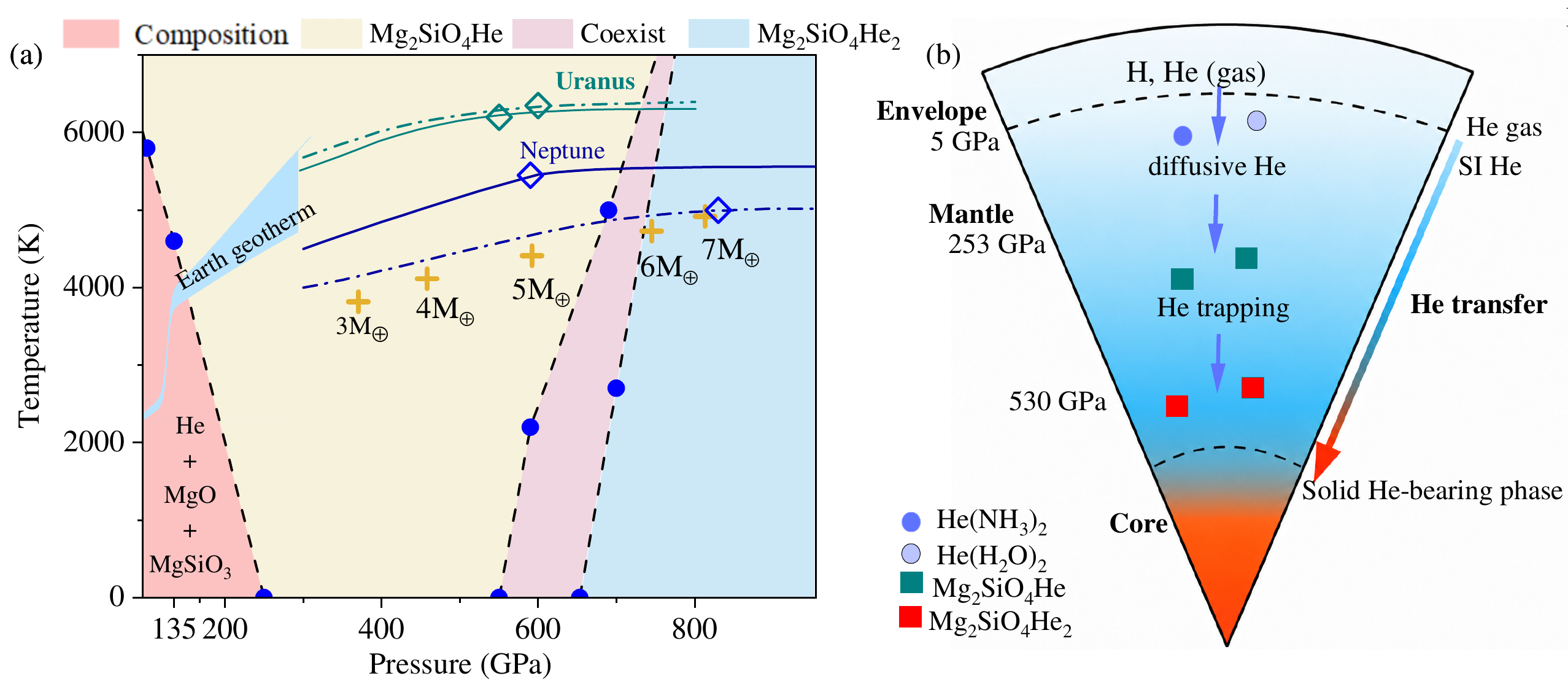}
   \end{tabular}
   \caption{\label{fig:4} (a) HPHT phase diagram for He silicates. The solid and dashed purple line corresponds to the U1 and U2 models of Uranus, respectively. The solid and dashed blue line corresponds to the N1 and N2b model of Neptune, respectively. The data of models are from ref.~\cite{nettelmann2013new}. The blue shadow region represents the P-T condition of PREM~\cite{katsura2010adiabatic}. Open rhombus indicates the core-mantle boundary conditions of giant planets. (b) Schematic for Helium trapping in the giant planets. The circle and square represent the gas/superionic state and solid state, respectively.}
\end{figure*}

The HPHT phase diagram defines the thermodynamic window in which experimental synthesis may be attempted. We construct it using quasi-harmonic free-energy calculations~\cite{togo2015first}. The formation Gibbs free energy of Mg$_2$SiO$_4$He at selected pressures is shown in Fig. 4(a) and Fig. S8. It becomes thermodynamically stable at 135 GPa and 4600 K, shifting the stability field substantially below that inferred from the 0 K enthalpy convex hull. The corresponding HPHT phase diagram [Fig. 4(a)] also shows that the coexistence region is narrowed once finite-temperature effects are included. AIMD simulations support the finite-temperature stability inferred from the quasi-harmonic calculations. Mg$_2$SiO$_4$He remains solid at 135 GPa and 5000 K [Fig. 3(d)], while Mg$_2$SiO$_4$He$_2$ remains solid below 7000 K, as indicated by bounded atomic displacements (Fig. S9). No diffusive motion of helium is observed within the simulation time window. This behavior is similar to that reported for dense He-bearing oxides such as SiO$_2$He~\cite{ding2022formation,liu2022partially} and FeO$_2$He~\cite{zhang2018rare}, but contrasts with the diffusive or superionic helium found in H$_2$OHe systems at lower pressures~\cite{liu2019multiple}. The difference is consistent with the confinement of helium inside dense silicate cavities rather than transport through an open or dynamically disordered network. To facilitate future experimental identification, we calculated the Raman-active modes and X-ray diffraction patterns of the predicted He-bearing silicates under extreme pressure, as shown in Fig. S10.

The predicted stability fields of magnesium silicate–helium compounds under HPHT conditions suggest their potential relevance to planetary interiors. Uranus and Neptune usually contain substantial atmospheric helium. However, recent compositional-gradient models suggest that their interiors may involve partial mixing between H/He-rich, volatile-rich, and rocky components rather than a sharply separated three-layer structure~\cite{kim2021atomic,pan2023magnesium,liu2019multiple,liu2020plastic}. Under such conditions, helium redistribution associated with possible mobile He-bearing H$_2$O–He~\cite{liu2019multiple} or NH$_3$–He~\cite{shi2020formation} phases could provide additional opportunities for interaction between helium and silicate/oxide materials at depth. In addition, another newly rock-rich interior models~\cite{ramirez2026reassessing,morf2025icy} for the giant planets allow coexist of rocks, helium, hydrogen, and ices in the envelope and mantle layers. These developments suggest that interactions between helium and Mg–silicate frameworks may occur under extreme planetary conditions. Moreover, the calculated stability fields of the Mg–silicate helium phases overlap with estimated hot-ice-layer conditions of Uranus/Neptune and with proposed super-Earth adiabats~\cite{nettelmann2013new,sotin2007mass}, giving a constrained P–T window where such trapping could occur. Within these frameworks, Mg–silicate helium phases provide a possible microscopic route for helium trapping in deep planetary interiors, which is a newly constrained perspective on redistribution of helium inside ice giants, although their actual formation and abundance would depend on local composition, helium availability, and kinetic constraints. In addition, The potential influence of these He-bearing phases on planetary heat transport was further assessed by calculating their lattice thermal conductivity using the thermal conductivity based on the Boltzmann transport (implemented in ShengBTE~\cite{PhysRevB.92.075405,li2014shengbte,PhysRevB.99.020305}) equation. At 520 GPa and 6000 K, Mg$_2$SiO$_4$He exhibits a thermal conductivity of 13.50 W m$^{-1}$ K$^{-1}$, which remains at 12.35 W m$^{-1}$ K$^{-1}$ at 600 GPa and 6000 K, comparable to that of 2MgO–H$_2$O under similar conditions. For Mg$_2$SiO$_4$He$_2$, it yields higher conductivities of 16.94 W m$^{-1}$ K$^{-1}$ at 720 GPa, 6300 K. These results indicate that He-bearing silicates, if present under such conditions, could contribute to heat transport in dense planetary interiors (Fig. S11). \edityk{Recent studies on hydrous Mg-silicates have highlighted the importance of Mg-rich silicate frameworks in volatile storage and transport during early Earth evolution. Considering that hydrous Mg-silicates exhibit stability under extreme pressure–temperature conditions overlapping with those identified for Mg$_2$SiO$_4$He, Mg-rich silicate frameworks may represent potential hosts for multiple volatile elements in deep planetary environments. Under such conditions, structural reconstruction of Mg-silicate frameworks could facilitate helium incorporation through cavity confinement, providing a possible mineralogical pathway for helium accommodation. During subsequent planetary differentiation and pressure evolution, Mg$_2$SiO$_4$He-bearing regions could become destabilized, potentially enabling helium redistribution and incorporation into other deep-Earth helium-bearing phases such as FeO$_2$He This conceptual scenario (Fig. S12) provides a possible mineralogical link between high-pressure silicate evolution and helium redistribution pathways in planetary interiors.}

In summary, our structure searches combined with first-principles calculations reveal two helium-bearing silicates, Mg$_2$SiO$_4$He and Mg$_2$SiO$_4$He$_2$, over a broad high-pressure range. Their formation is enabled by pressure-induced reorganization of the Mg–Si–O framework, which creates interstitial cavities for helium accommodation, while thermodynamic analysis indicates that favorable volume reduction under compression provides a major contribution to their stability. Finite temperature Gibbs free-energy calculations further show that the stability field of Mg$_2$SiO$_4$He is not restricted to the multi-megabar 0 K regime, but can extend toward pressures near 135 GPa under extreme thermal conditions. ~\edityk{This finding demonstrates that the structural adaptability of dense mineral frameworks can provide an additional pathway for noble gas incorporation beyond pre-existing void filling or chemical bonding.} Helium transport within planetary interiors could provide the compositional setting for contact between He and Mg–silicate materials, allowing Mg-silicates helium formation to be considered as a possible microscopic contribution to deep-interior compositions. The present results enrich the family of He-bearing compounds and show refresh understanding for planets through viable helium-bearing compounds. 

\section{Acknowledgments}
The authors acknowledge funding from the NSFC under grants Nos. 12474012, 12574064, 12174160, 12074154. Y.L. acknowledges the funding from the Six Talent Peaks Project. Y.L. and J.S. and 333 High-level Talents Project of Jiangsu Province. All the calculations were performed at the High Performance Computing Center of the School of Physics and Electronic Engineering of Jiangsu Normal University. This work was also supported by the National Natural Science Foundation of China (grant number. T2495231, 12125404, 123B2049), the Basic Research Program of Jiangsu (Grant BK20233001, BK20241253), the AI \& AI for Science program of Nanjing University, Artificial Intelligence and Quantum physics (AIQ) program of Nanjing University, and the Fundamental Research Funds for the Central Universities.

\bibliography{paper}

\end{document}


\title{Helium Trapping in Mg–Silicates at Multi-Megabar Pressures}

\author{Kang Yang}\thanks{These authors contributed equally}
\affiliation{\jsnu}
\author{Tianheng Huang}\thanks{These authors contributed equally}
\affiliation{\nanda}
\author{Wenwen Cui}
\affiliation{\jsnu}
\author{Jian Hao}
\affiliation{\jsnu}
\author{Jingming Shi}\email{jingmingshi@jsnu.edu.cn}
\affiliation{\jsnu}
\author{Jian Sun}\email{jiansun@nju.edu.cn}
\affiliation{\nanda}
\author{Yinwei Li}\email{yinwei\_li@jsnu.edu.cn}
\affiliation{\jsnu}
\text{}
\date{\today}

\pacs{}
\maketitle

\section{Method}
Various compositions in the MgO-SiO$_2$-He system are explored at high pressures of 400 GPa and 700 GPa using the particle swarm optimization algorithm as implemented in the {\sc calypso} code~\cite{wang2010crystal,wang2012calypso,gao2019interface,shao2022symmetry}. The structural predictions were cross-checked using the Magus code~\cite{xia2018novel,gao2021enhancing,han2025efficient}. We trained a machine-learning neural network potential for the MgO-SiO$_2$-He system using NEP and GPUMD~\cite{PhysRevB.104.104309} method, which directly uses relative atomic coordinates to describe local atomic environments to obtain atomic energies, while forces are obtained by taking the derivatives of the energies. The benchmarks of machine learning potentials are shown in Fig. S13. Our dataset was built by randomly generating 2400 MgO-SiO$_2$-He ternary structures in the pressure range from 400 GPa to 600 GPa. The structural relaxation and electronic properties were calculated by using {\sc vasp} code~\cite{kresse1996efficient}. We adopted the generalized gradient approximation (GGA) in the form of the Perdew-Burke-Ernzerhof (PBE)~\cite{PhysRevLett.77.3865} functional. We consider the valence electrons of 2$s^2$2$p^6$, 2$s^2$2$p^2$,2$s^2$2$p^4$ and 1$s^2$ for Mg, Si, O and He as electrons-ions interaction within the projector augmented wave (PAW) method. The first-Brillouin zone was sampled by using Monkhorst-Pack $k$-points with a grid density of 0.2~\AA$^{-1}$ to achieve convergence in total energy (better than 1 meV per atom). The plane wave basis set was expanded up to a cutoff energy of 1000 eV. The phonon calculations were performed with the {\sc phonopy} code~\cite{togo2015first}. To study the matter states of the predicted compound, we employ supercells of 2 × 2 × 1 and 2 × 2 × 1 for Mg$_2$SiO$_4$He (192 atoms) and Mg$_2$SiO$_4$He$_2$ (216 atoms) with only $\Gamma$ point for the Brillouin zone to perform $ab$ $initio$ molecular dynamics (AIMD) simulations at high temperature, which were performed in the canonical (NVT) ensemble applying Nos\'{e}-Hoover thermostat. Each simulation consists of 10000 time steps with a time step of 1 fs. We used the Boltzmann transport equation to calculate thermal conductivity, as implemented in ShengBTE package~\cite{PhysRevB.99.020305,PhysRevB.92.075405,li2014shengbte}
The mean-square displacements (MSD) are calculated from the atomic configuration information in MD simulation. It can be expressed as 
\begin{equation}
\label{eq1}
\left\langle[\vec{r}(t)]^2\right\rangle=\frac{1}{N} \sum_{i=1}^N\left\langle\left[\overrightarrow{r_i}\left(t+t_0\right)-\overrightarrow{r_i}\left(t_0\right)\right]^2\right\rangle,
\end{equation}
where $\overrightarrow{r_i}\left(t\right)$ is the displacement of the $i$th each element at time $t$, and $N$ is the total number of the element in the system.

To obtain the velocities of the predicted compounds at high pressure and high temperature, we use the stress-strain relations based on the AIMD to calculate the elastic constant $C_{ij}$. Each simulation by $NVT$ ensemble run for 2 ps and the structural data were taken as input to
compute the elastic parameters. The equation is below as
\begin{equation}
\label{eq2}
\sigma_{i j}=C_{i j k l} \varepsilon_{k l},
\end{equation}
where $\sigma_{ij}$ refers to stress tensor, $\varepsilon_{kl}$ refers to strain tensor, and $C_{ijkl}$ represents fourth-order elastic modulus. For the orthorhombic crystal system investigated in this work, we calculated the thirteen nonequivalent elastic constants, C11, C12, C13, C16, C22, C23, C26, C33, C36, C44, C45, C55, and C66. The elastic properties were estimated using the Voigt-Reuss-Hill scheme.
The bulk and shear moduli are defined as follows:
\begin{equation} \label{eq:5}
\mathrm{B}=\frac{B_V+B_R}{2}, \quad \mathrm{G}=\frac{G_V+G_R}{2},
\end{equation}
where $B_V$, $G_V$, $B_R$, and $G_R$ stand for bulk and shear modulus within the Voigt model and Reuss model~\cite{chandrasekar1989calculation}, respectively. Subsequently, the compression ($V_P$) and shear ($V_S$) velocities are obtained from standard relations:
\begin{equation} \label{eq6}
\begin{aligned} & V_P=\sqrt{\frac{B+\frac{4 G}{3}}{\rho}}, & V_S=\sqrt{\frac{G}{\rho}}.\end{aligned}
\end{equation}

We used the Boltzmann transport equation to calculate thermal conductivity, as implemented in ShengBTE package. In this approach, a supercell 2 x 2 x 4 Mg$_2$SiO$_4$He and Mg$_2$SiO$_4$He$_2$ with only gamma point sampling were employed to determine the third-order interatomic force constants and 3rd nearest neighbors are used to obtain converged three-phonon scattering rates. 

For Mg$_2$SiO$_4$He, we also examined the high-pressure elastic response over 120–135 GPa. The calculated elastic constants, density, and seismic velocities are summarized in Fig. S14. The elastic constants satisfy the mechanical stability criteria throughout this range, and the bulk and shear moduli obtained from Hill averaging increase smoothly with pressure. The velocity–density relation gives a clearer view of this behavior: both the compressional and shear wave velocities increase monotonically with density and follow a Birch-type trend, rather than appearing as anomalous outliers caused by helium incorporation. The near-agreement with seismic reference values suggests that the phase has a physically reasonable deep-interior elastic response over this pressure range. These data may be viewed as a property-based reference for possible relevance under extreme lower-mantle conditions.

The vacancy formation energy evaluated by the equation: E$_{vac}$ = H(supercell with one He vacancy) + H(He) - H(perfect He-bearing supercell), while supercel 2x1x4 and 2x1x3 were adopt, showing the similar results.

\section{Supplementary Table and Figures}

\begin{figure*}[htp]
	\centering \includegraphics[width=0.9\linewidth,angle=0]{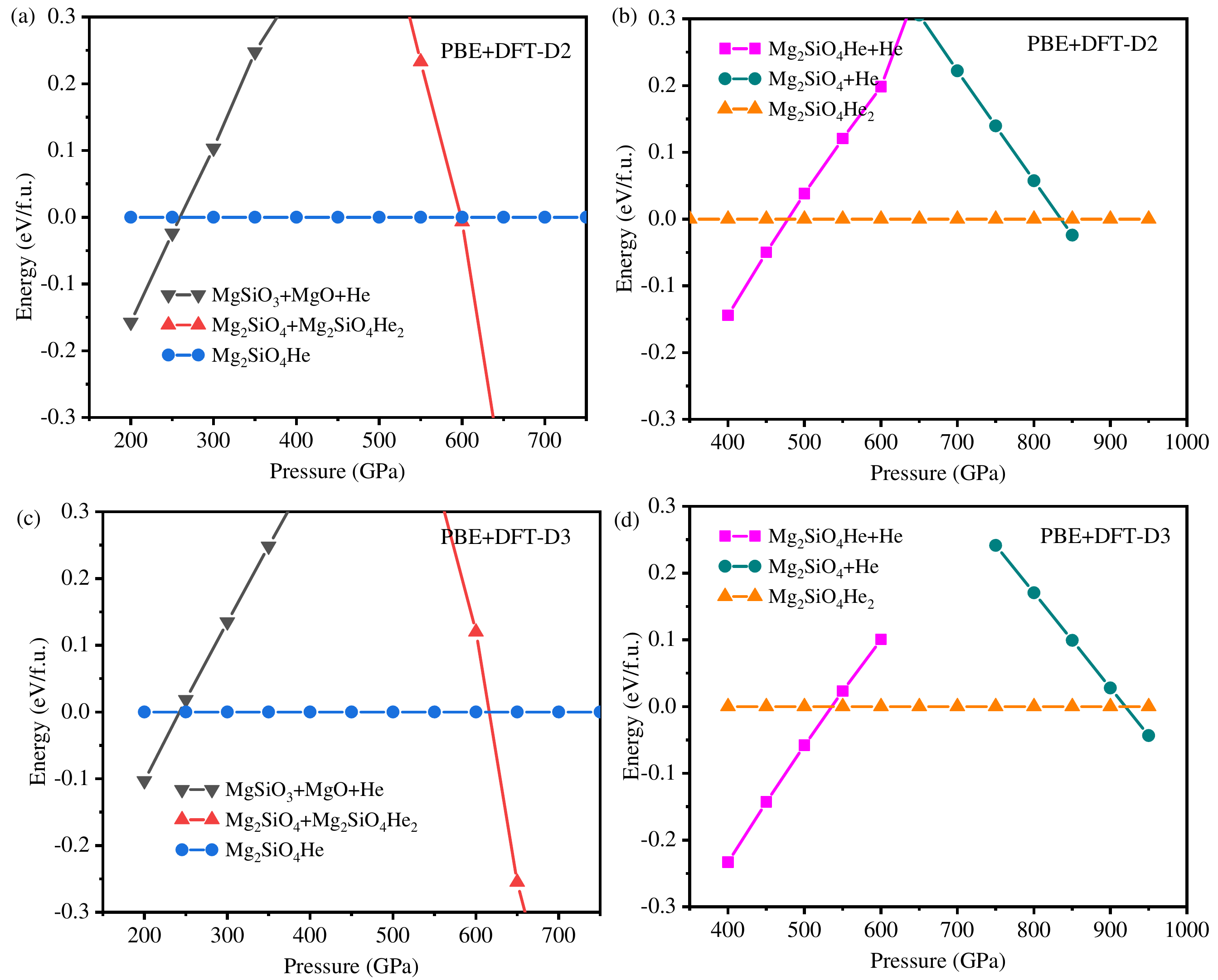}
	    \caption{\label{fig:S1} Formation enthalpy at different pressures, which is calculated by PBE+DFT-D3 and PBE+DFT-D2.}
\end{figure*}

\begin{figure*}[htp]
	\centering \includegraphics[width=0.6\linewidth,angle=0]{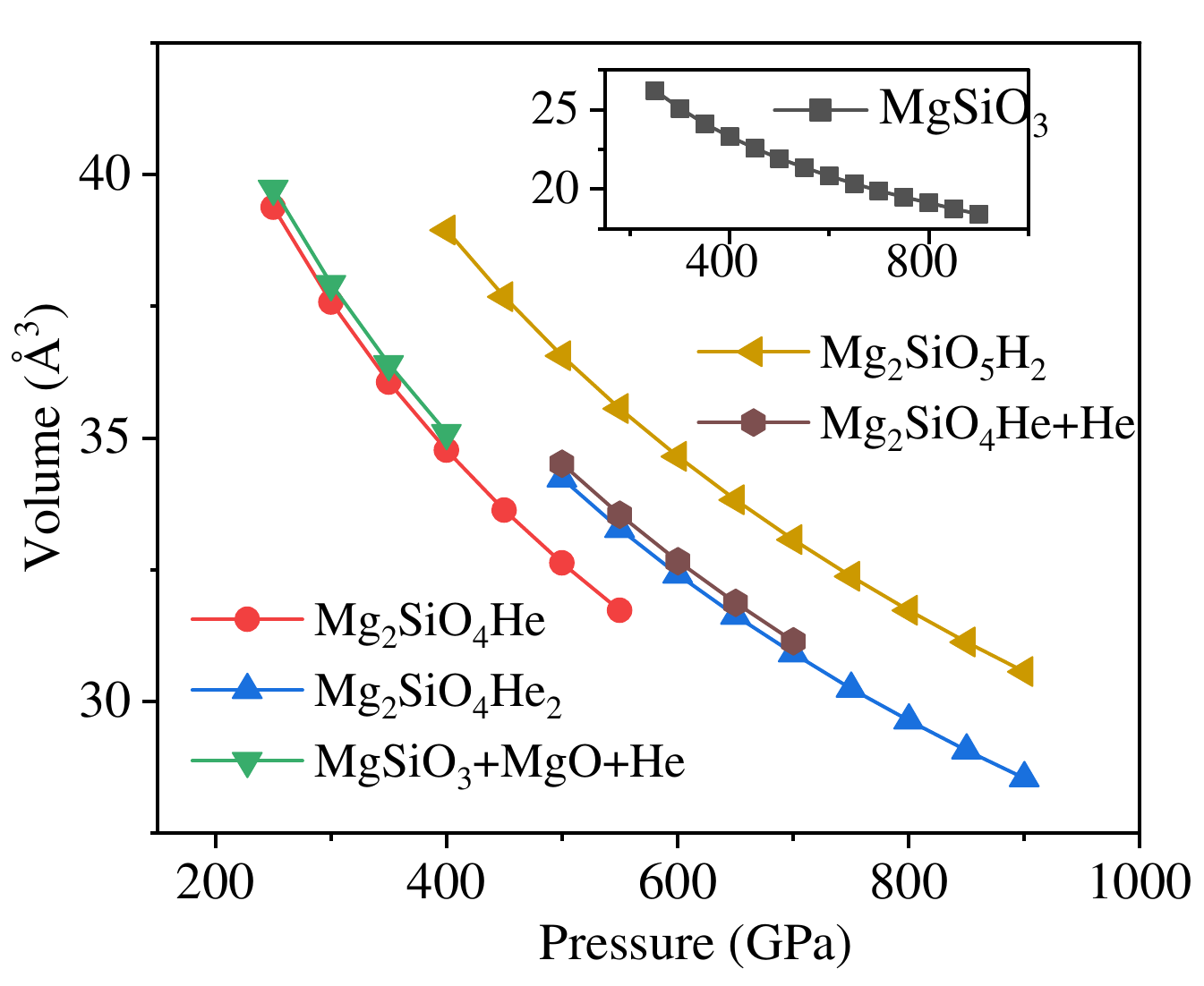}
	    \caption{\label{fig:S2} Equation of states for well-known compounds.}
\end{figure*}

\begin{figure*}[htp]
	\centering
 \includegraphics[width=0.8\linewidth,angle=0]{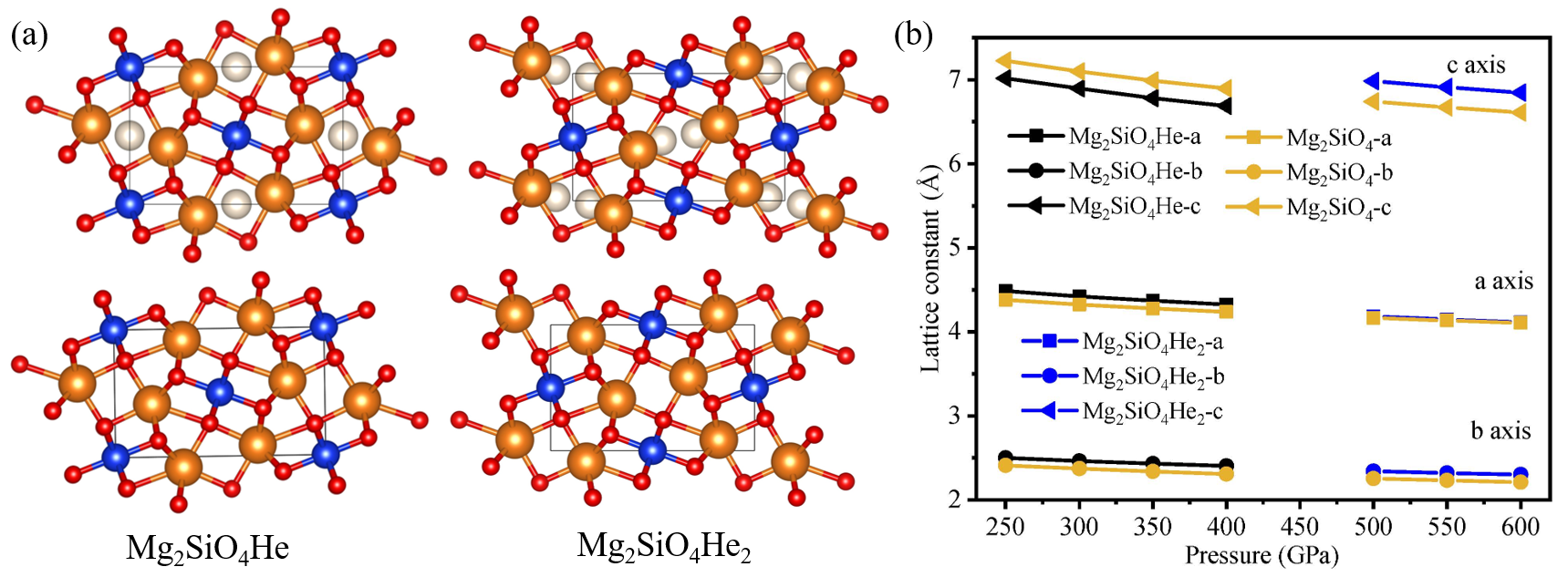}
	    \caption{\label{fig:1} Stuctural model of $Pbam$ phase of the helium-bearing compound Mg$_2$SiO$_4$He and Mg$_2$SiO$_4$He$_2$ (top panel) and the fully relaxed Mg$_2$SiO$_4$ which remove the helium atoms. (b) The static data of the lattice constants for Mg$_2$SiO$_4$, Mg$_2$SiO$_4$He$_2$, and Mg$_2$SiO$_4$He.}
\end{figure*}


\begin{figure*}[htp]
	\centering
 \includegraphics[width=0.6\linewidth,angle=0]{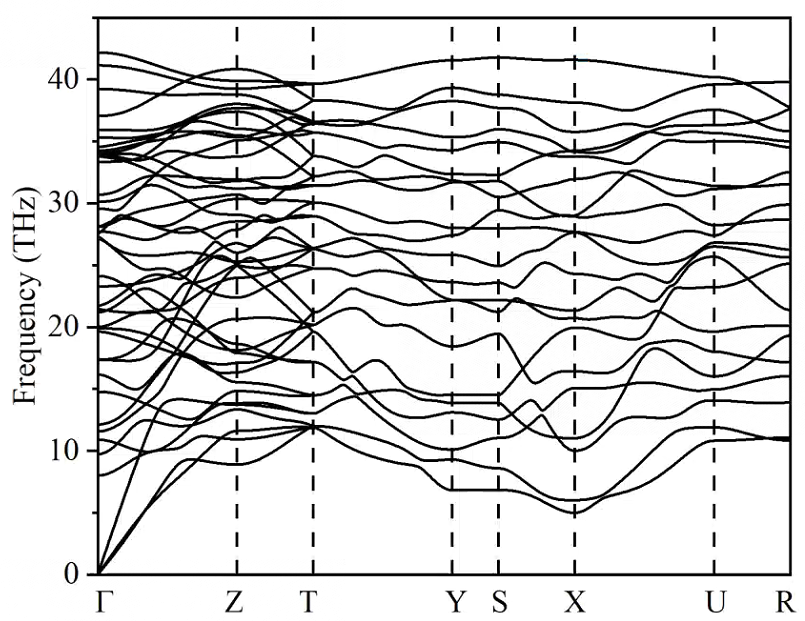}
	    \caption{\label{fig:1} The calculated phonon dispersion of Mg$_2$SiO$_4$ at 135 GPa.}
\end{figure*}

\begin{figure*}[htp]
	\centering \includegraphics[width=0.65\linewidth,angle=0]{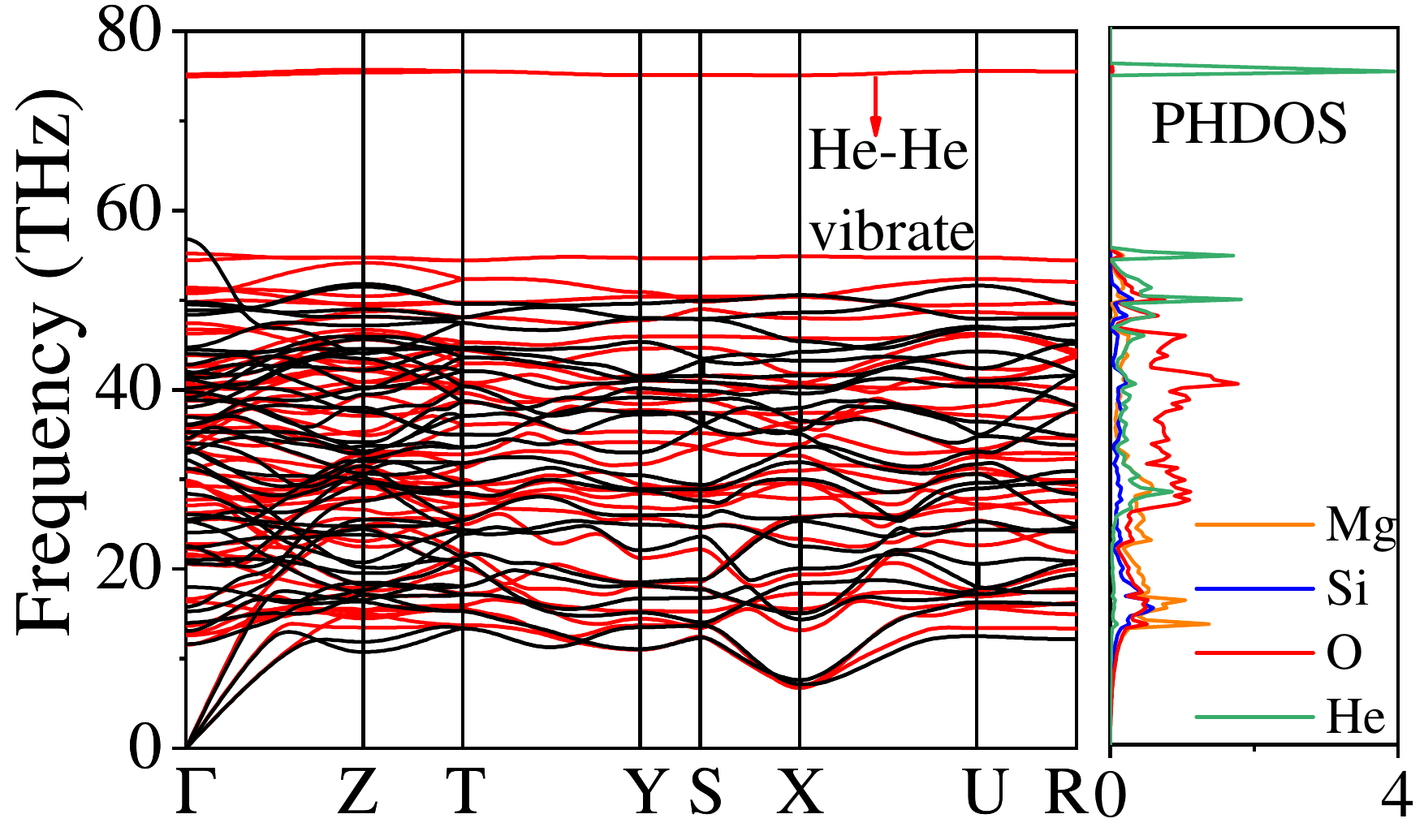}
	    \caption{\label{fig:1} The calculated phonon dispersion at 600 GPa, respectively. Red line represents the Mg$_2$SiO$_4$He$_2$, while black line indicates the Mg$_2$SiO$_4$He. Projected phonon density of states is Mg$_2$SiO$_4$He$_2$.}
\end{figure*}

\begin{figure*}[htp]
	\centering \includegraphics[width=0.6\linewidth,angle=0]{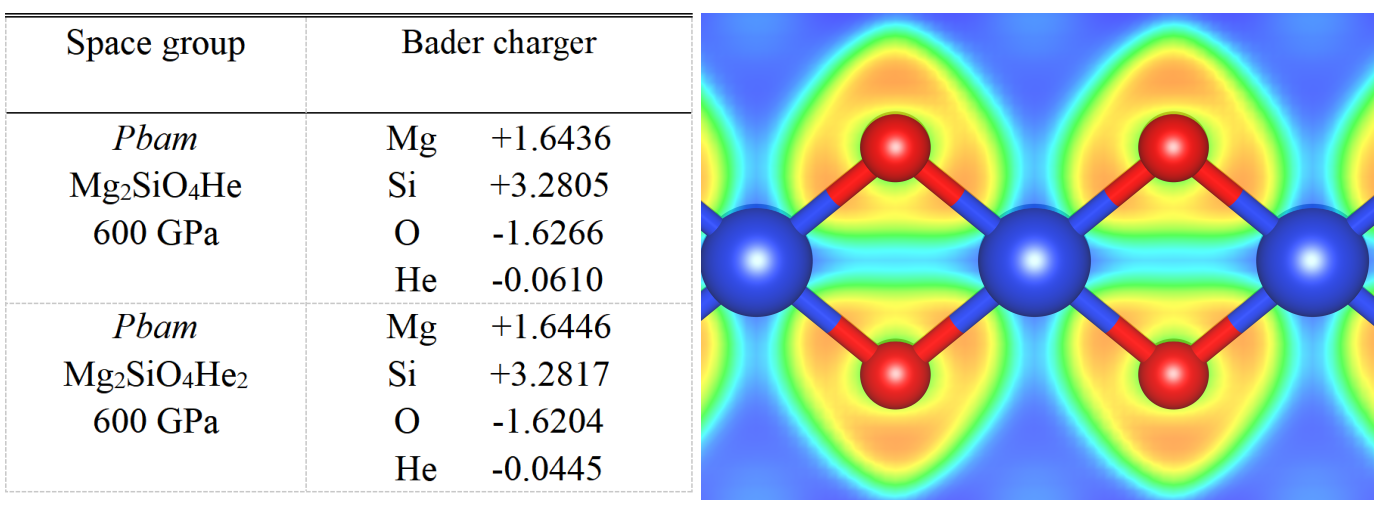}
	    \caption{\label{fig:1} Bader Charge and similar Si-O bond of electronic localization functions for the predicted helium-containing compound and at 600 GPa.}
\end{figure*}

\begin{figure*}[htp]
	\centering \includegraphics[width=0.7\linewidth,angle=0]{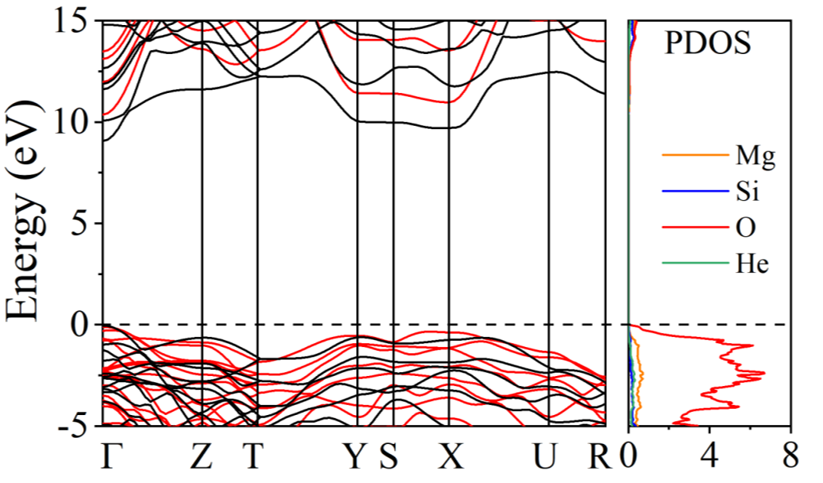}
	    \caption{\label{fig:1} The calculated electronic properties at 600 GPa. Red line represents the Mg$_2$SiO$_4$He$_2$, while black line indicates the Mg$_2$SiO$_4$He. Projected density of states is Mg$_2$SiO$_4$He$_2$.}
\end{figure*}

\begin{figure*}[htp]
	\centering \includegraphics[width=0.85\linewidth,angle=0]{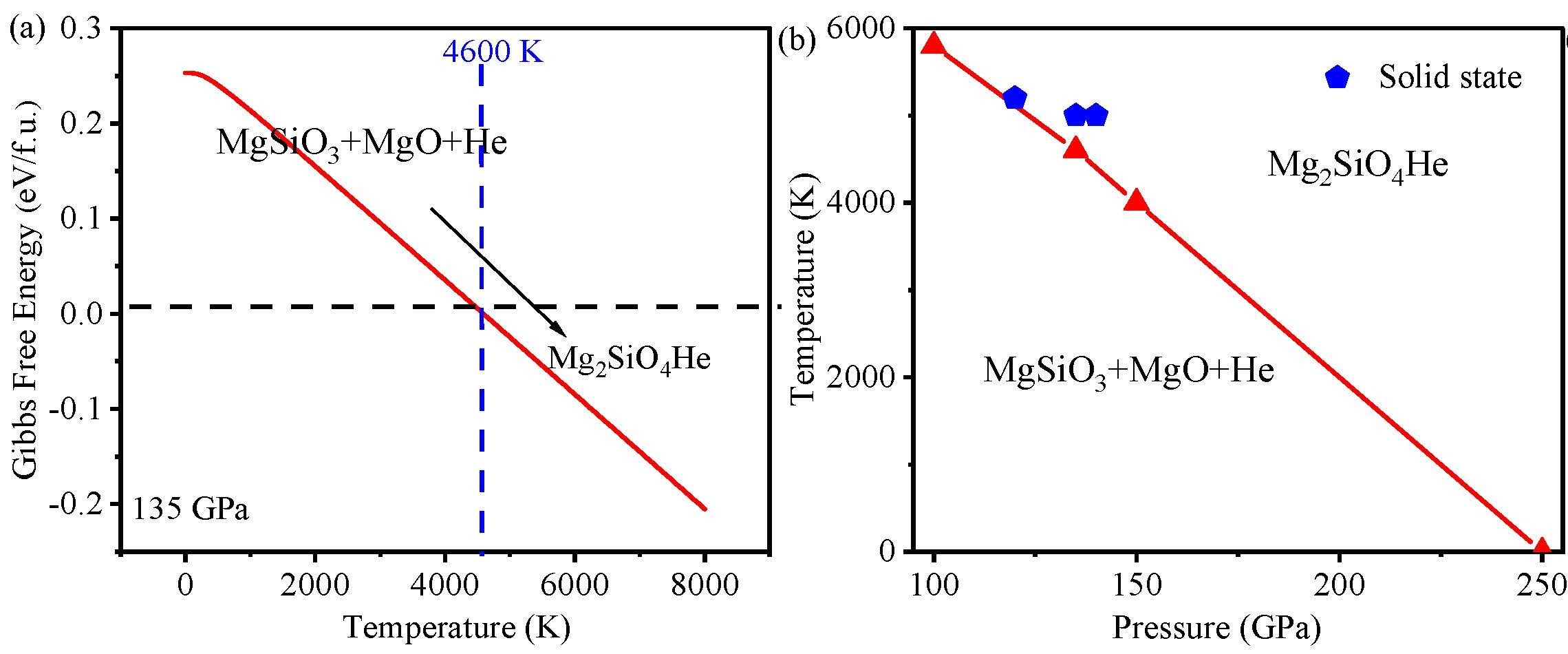}
	    \caption{\label{fig:1} (a) Gibbs free energy of formation of Mg$_2$SiO$_4$He at 135 GPa and different temperatures. (b) The revised high pressure and high temperature phase diagram around geophysically plausible extreme conditions.}
\end{figure*}

\begin{figure*}[htp]
	\centering \includegraphics[width=0.5\linewidth,angle=0]{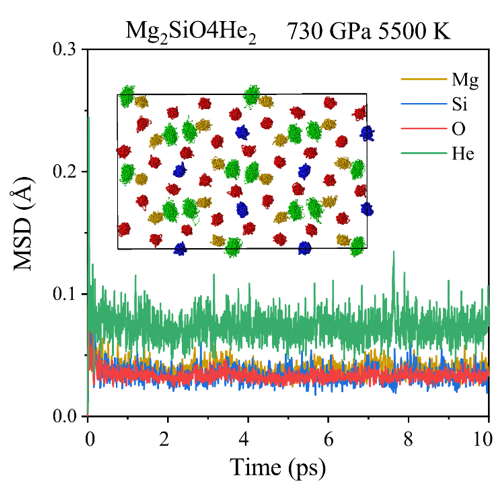}
	    \caption{\label{fig:1} The calculated MSD results for Mg$_2$SiO$_4$He$_2$}
\end{figure*}

\begin{figure*}[htp]
	\centering \includegraphics[width=0.8\linewidth,angle=0]{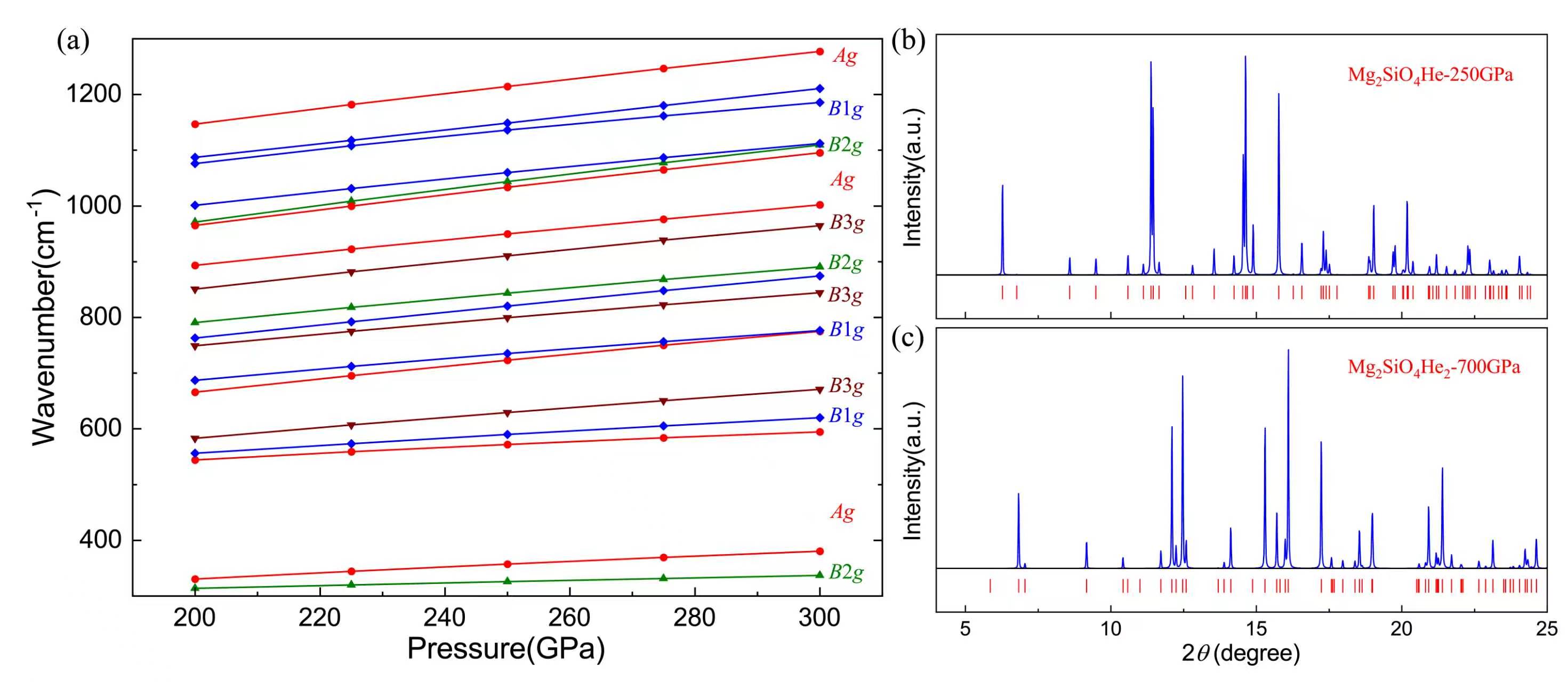}
	    \caption{\label{fig:1} The calculated positions of Raman peaks and x-ray diffraction patterns of Mg$_2$SiO$_4$He and Mg$_2$SiO$_4$He$_2$. (a) Pressure dependence of the calculated Raman peaks. (b) The calculated x-ray diffraction pattern of Mg$_2$SiO$_4$He at 250 GPa. (c) The calculated x-ray diffraction pattern of Mg$_2$SiO$_4$He$_2$ at 700 GPa. The X-ray energy was set to 30 keV ($\lambda=0.4133\,\text{\AA}$).}
\end{figure*}

\begin{figure*}[htp]
	\centering
 \includegraphics[width=0.3\linewidth,angle=0]{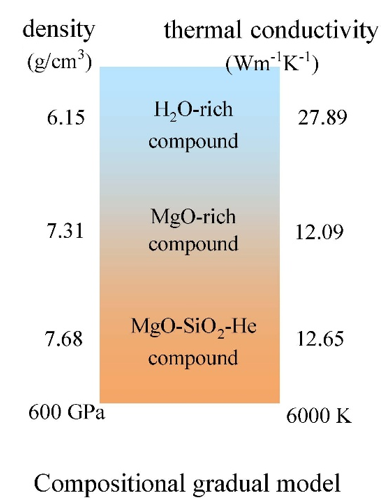}
	    \caption{\label{fig:1} Thermal conductivity comparison for Mg-silicates helium and MgO-H$_2$O.}
\end{figure*}
\begin{figure*}[htp]
	\centering
 \includegraphics[width=0.5\linewidth,angle=0]{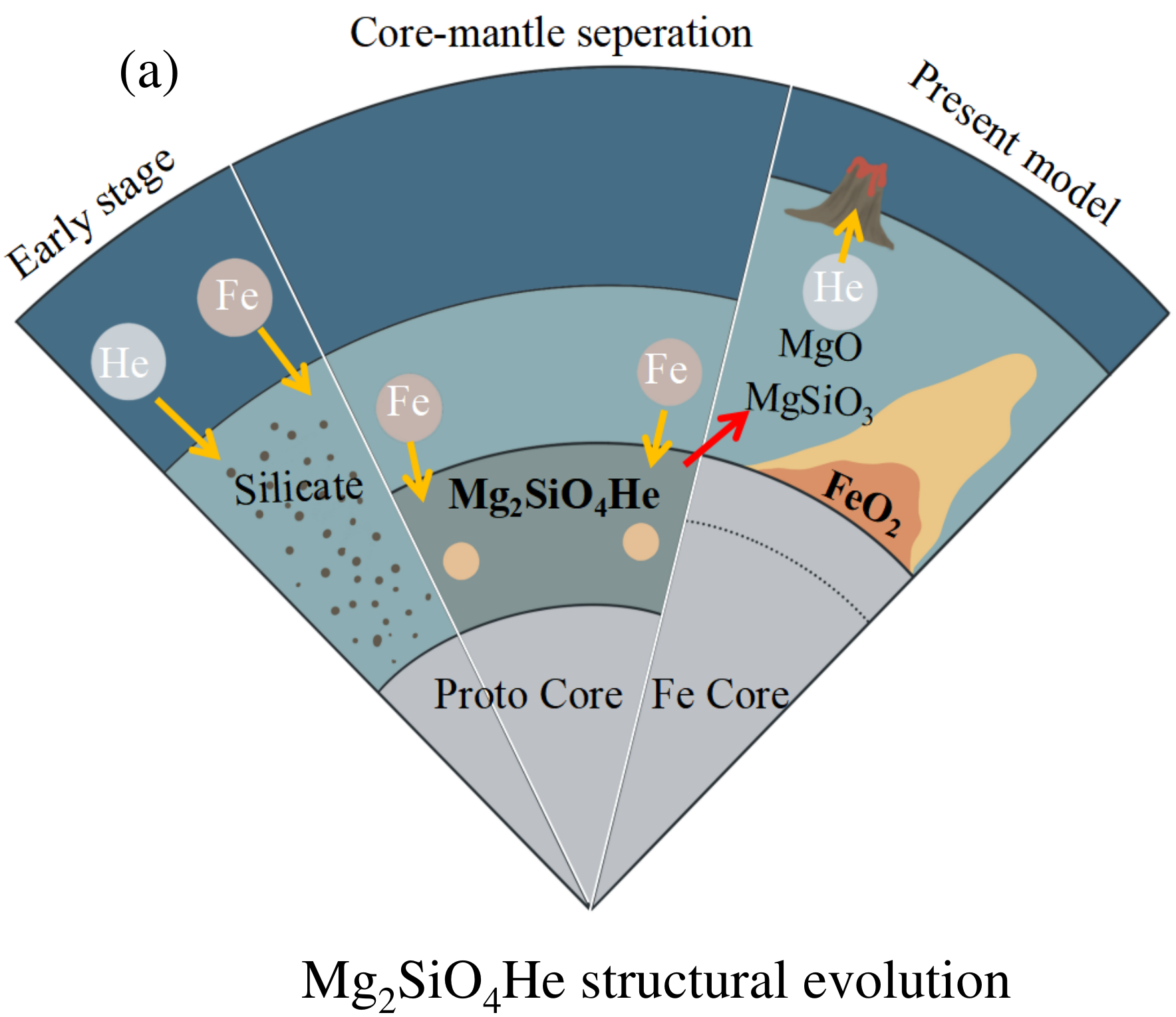}
	    \caption{\label{fig:1} Schematic illustration about the structural evolution of Mg$_2$SiO$_4$He during the Earth’s formation}
\end{figure*}

\begin{figure*}[htp]
	\centering
 \includegraphics[width=0.7\linewidth,angle=0]{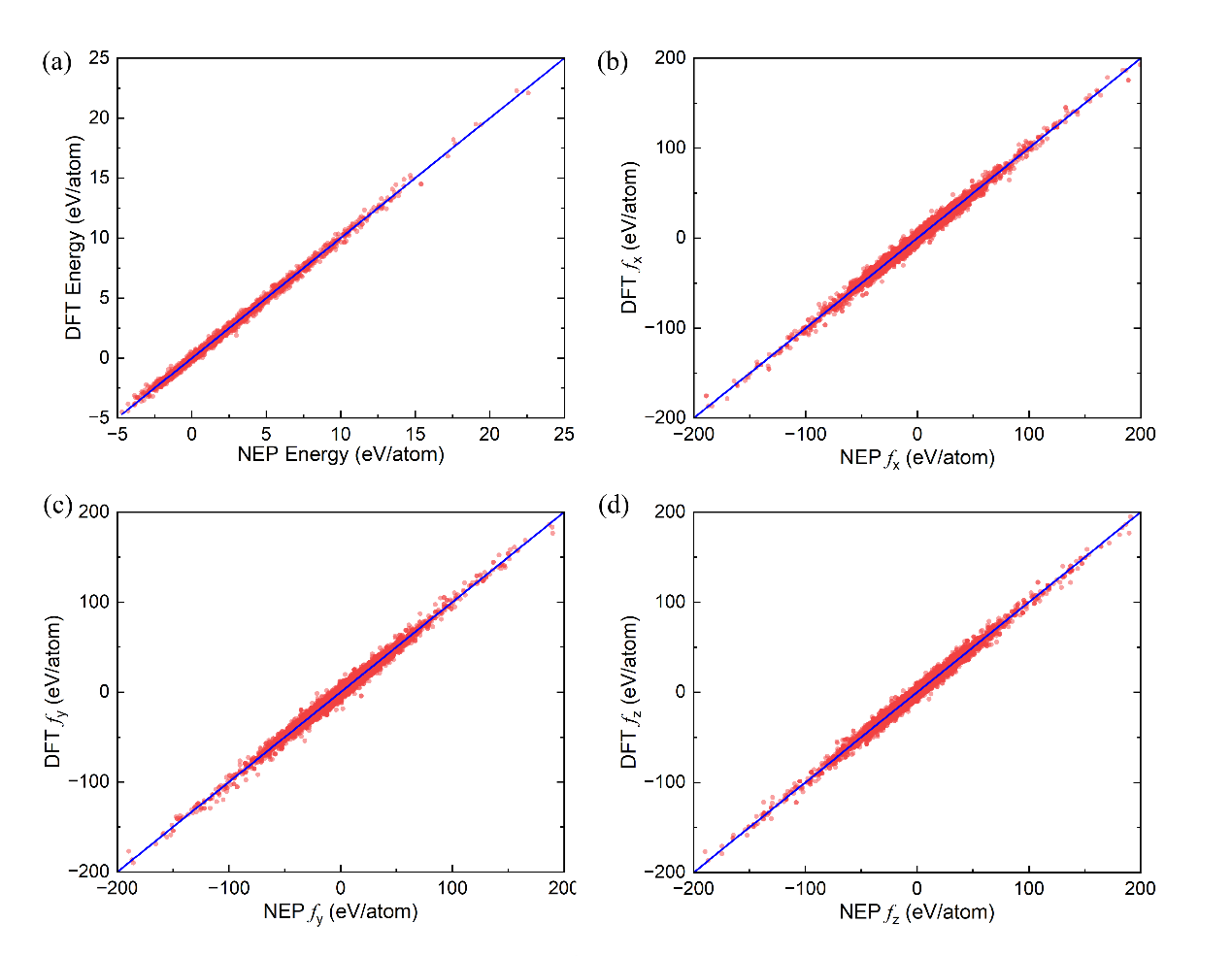}
	    \caption{\label{fig:1} The benchmarks of machine learning potentials. The atomic energy (a) and the forces (b-d) of the MgO-SiO$_2$-He system calculated using the machine-learning neural network potential comparing to the results from DFT calculations.}
\end{figure*}

\begin{figure*}[htp]
	\centering \includegraphics[width=0.6\linewidth,angle=0]{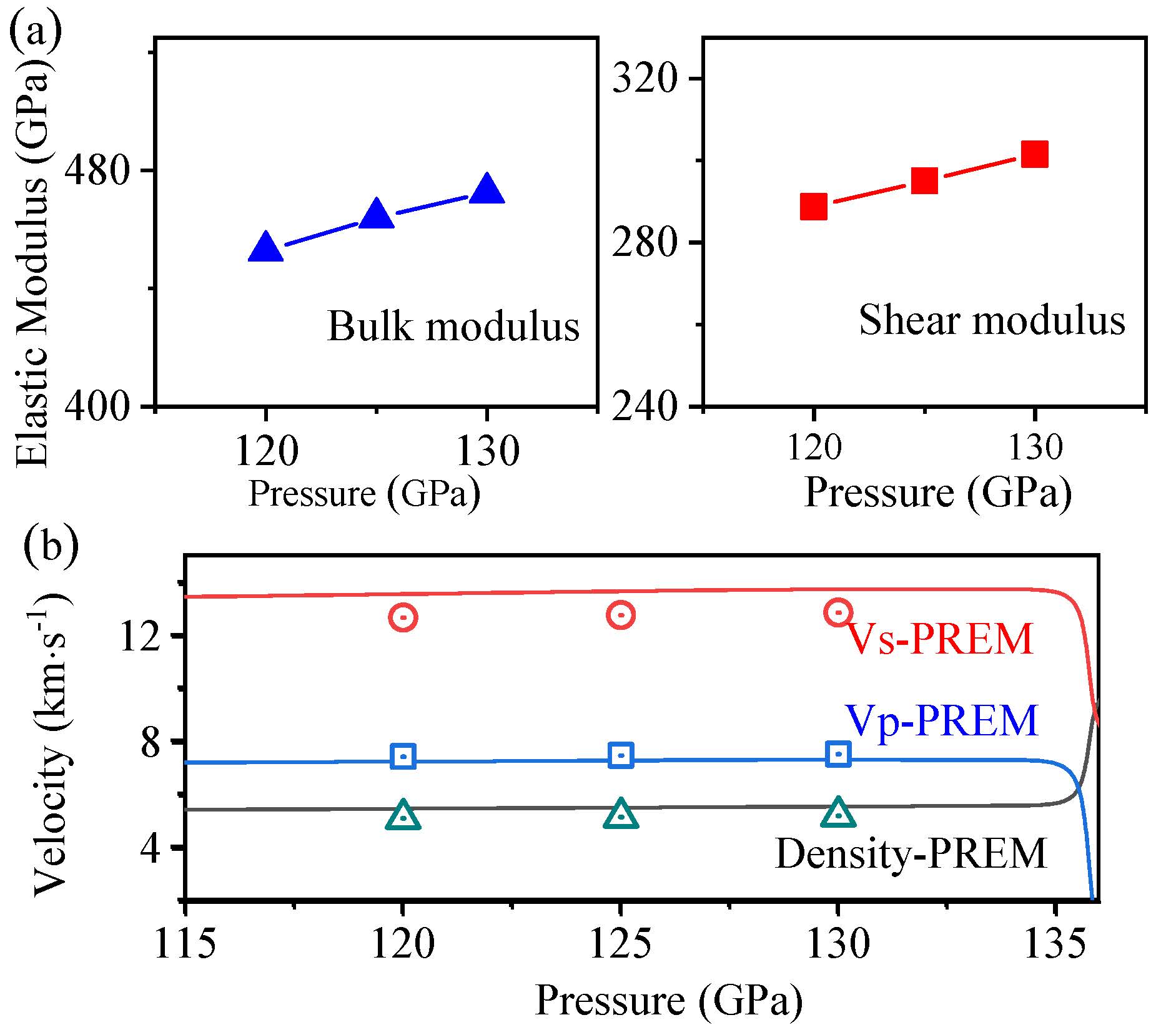}
	    \caption{\label{fig:1} (a) The elastic modulus of Mg$_2$SiO$_4$He at different pressure and zero K (b) The mean seismic wave speeds and density as a function of pressure for Mg$_2$SiO$_4$He.The colored lines represent velocity and density from the PREM.}
\end{figure*}

\bibliography{paper}